\documentclass[aps, prl, reprint, superscriptaddress, nofootinbib, bibnotes]{revtex4-2}

\usepackage{graphicx}
\usepackage{bm}
\usepackage{amsmath,amssymb}
\usepackage{booktabs}
\usepackage{xcolor}
\usepackage{hyperref}
\hypersetup{colorlinks=true, linkcolor=blue!60!black, citecolor=blue!60!black, urlcolor=blue!60!black}
\usepackage[normalem]{ulem}

\newcommand{\program}[1]{\textsc{#1}}

\begin{document}

\title{Adaptive gravitational-wave inference and decision-making at catalogue scale}
\author{Nikhil Sarin}
\email{ns2043@cam.ac.uk}
\thanks{ORCID: \href{https://orcid.org/0000-0003-2700-1030}{0000-0003-2700-1030} (corresponding author)}
\affiliation{Kavli Institute for Cosmology Cambridge, Madingley Road, Cambridge CB3 0HA, United Kingdom}
\affiliation{Institute of Astronomy, University of Cambridge, Madingley Road, Cambridge CB3 0HA, United Kingdom}
\author{James Alvey}
\thanks{ORCID: \href{https://orcid.org/0000-0003-2020-0803}{0000-0003-2020-0803}}
\affiliation{Kavli Institute for Cosmology Cambridge, Madingley Road, Cambridge CB3 0HA, United Kingdom}
\affiliation{Institute of Astronomy, University of Cambridge, Madingley Road, Cambridge CB3 0HA, United Kingdom}

\date{\today}
\begin{abstract}
\noindent 
Gravitational-wave (GW) inference pipelines currently rely on experts to inspect events, choose follow-ups, and curate GW catalogues. Fast GW parameter estimation (PE) makes this loop the bottleneck. We automate this judgement using open-weight large language models (LLMs) that request follow-ups and evaluate outcomes. Across $10^{4}$ simulated events, our system runs autonomously from initial PE through to the recovery of the input mass distribution. 
This provides a path to automated GW catalogues, auditable decision trails, and decision-making modelled as part of the selection function. 
\end{abstract}

\maketitle

\noindent\emph{Introduction.---} Since the first detection of a binary black-hole merger~\cite{LIGOScientific:2016aoc}, gravitational-wave catalogues have grown from $11$ events in GWTC-1~\cite{LIGOScientific:2018mvr} to about $90$ in GWTC-3~\cite{KAGRA:2021vkt}, $218$ in GWTC-4.0~\cite{LIGOScientific:2025slb} and $390$ in GWTC-5.0~\cite{TheLIGOScientificCollaboration2026}. The fifth observing run (O5) of LIGO, Virgo and KAGRA is expected to add binary black holes at a rate of order $10^3$ per year~\cite{KAGRA:2013rdx}. Much of the science of these catalogues comes from combining events, through the mass, spin and redshift distribution of black holes~\cite{KAGRA:2021duu}, cosmology from that distribution~\cite{Ezquiaga:2022zkx} and tests of general relativity across events~\cite{LIGOScientific:2021sio}. Each of these results depends on (a) how well every event is analysed and (b) which events are admitted into the catalogues.

Producing a catalogue and the population results built on it is a sequence of expert decisions around trusted software pipelines~\cite{KAGRA:2021vkt,LIGOScientific:2025slb,KAGRA:2021duu}. In particular, the data around each candidate event are checked and, where needed, cleaned of instrumental transients~\cite{LIGO:2021ppb,Davis:2020nyf,Pankow:2018qpo}, after which each event undergoes a parameter-estimation (PE) analysis, which is then inspected. Events that look problematic are analysed again, perhaps with a different waveform model, with more thorough sampling, with a wider prior, or with a different treatment of the noise. Only then is it decided which events enter the population analysis, which is itself a hierarchical inference over the admitted events. We call this process -- in which what is computed next depends on what has been found so far -- \emph{adaptive inference}. Adaptive inference is already standard practice~\cite{LIGOScientific:2025zdk}; our contribution is to make its expert decisions executable at large scale.

GPU-based waveforms and compiled samplers (on CPUs or GPUs)~\cite{jax2018github,Edwards:2023sak,Wong:2023jim,Prathaban:2025gpu,Yallup:2025pnss,Yallup:2026abinitio,Ng:2026msf} and simulation-based inference~\cite{Dax:2021tsq,Dax:2022pxd,Dax:2024mcn} are removing the computational cost of each analysis: single-event inference now takes seconds to minutes~\cite{Alvey:2026speedlimit}, and the first analyses of $10^4$ events fit on one GPU in a day. The decisions around each analysis do not become faster in the same way. Even a conservative one minute of human time per event would amount to about $170$ hours for $10^4$ events, roughly a working year for $10^5$ and a decade for $10^6$, before any follow-up is run. Population results inherit every decision made upstream of them, and decisions made by people are difficult to repeat exactly. As such, their effect on a population result cannot be easily measured by e.g. rerunning them on simulated catalogues. This matters more as catalogues grow. The statistical uncertainty of a population parameter shrinks as $\sim 1/\sqrt{N}$, while a bias shared by many events does not, so a small systematic tendency in which events are admitted becomes significant, as is true for waveform systematics~\cite{Purrer:2019jcp,Moore:2021eok}.

Here, we automate adaptive inference across a catalogue. It needs the same ingredients as the manual process, namely fixed analysis pipelines, a fixed set of follow-up analyses, diagnostics that summarise each result, and a decision-maker that reads the diagnostics, chooses what to run next and interprets the outcome. The decision-maker has been the missing ingredient, since it must weigh diagnostics of different kinds together with physical context, which is hard to write as fixed rules. Language models that call software tools have begun to automate parts of scientific workflows~\cite{Bran:2023chemcrow,Lu:2024aiscientist,Moss:2025aicosmologist,VillaescusaNavarro:2025denario,Dong:2026gwagent}, and we use an open-weight language model in this role. We run this decision system on a simulated catalogue of $10^4$ O5 detections, from the first analysis of every event to the inferred mass distribution, and compare the events it admits with those admitted by fixed cuts on the same diagnostics and by a selection that knows each event's true class. Fixed cuts bias the population increasingly as the catalogue grows, whereas the adaptive loop recovers it as well as the selection by true class.

\begin{figure*}
\includegraphics[width=\textwidth]{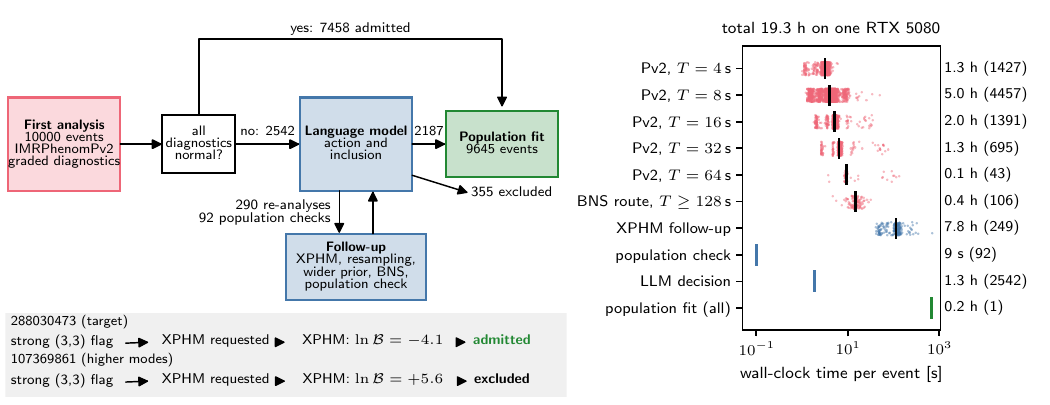}
\caption{\label{fig:loop}The adaptive analysis of the $10^4$-event catalogue illustrating the first-pass analysis, decision model actions, and final population count. Shaded rows trace two events with the same strong $(3,3)$ flag; the follow-up admits the target binary and excludes the higher-mode binary (Table~\ref{tab:examples}). Right: wall-clock time per event of each stage on one RTX~5080, with medians (black bars) and catalogue totals (right-hand column).}
\end{figure*}

\vspace*{6pt}
\noindent\emph{Simulated catalogue.---} 
Real GW catalogues can contain a heterogeneous set of events, such as binary neutron stars (BNS)~\cite{LIGOScientific:2020aai} and neutron-star black hole (NSBH) mergers~\cite{LIGOScientific:2021qlt} distinct from binary black holes (BBH), sine-Gaussian bursts, events with a glitch in one detector~\cite{Pankow:2018qpo}, binaries in the lower or the pair-instability mass gap~\cite{LIGOScientific:2020zkf,LIGOScientific:2020iuh} (that may be inconsistent with the rest of the BBH population), binaries with near-extremal spins~\cite{LIGOScientific:2025rsn}, and binaries with strong higher-order modes~\cite{LIGOScientific:2020stg}.
To mimic this heterogeneity in a controlled simulation setup, we take our target population to consist of BBHs injected with the precessing waveform model IMRPhenomPv2~\cite{Hannam:2013oca}, the model used in the first analysis, and we add the anomalous classes above to it. The task is to recover the mass distribution of the target BBHs autonomously, without being told which events are anomalous.

\begin{figure*}
\includegraphics[width=\textwidth]{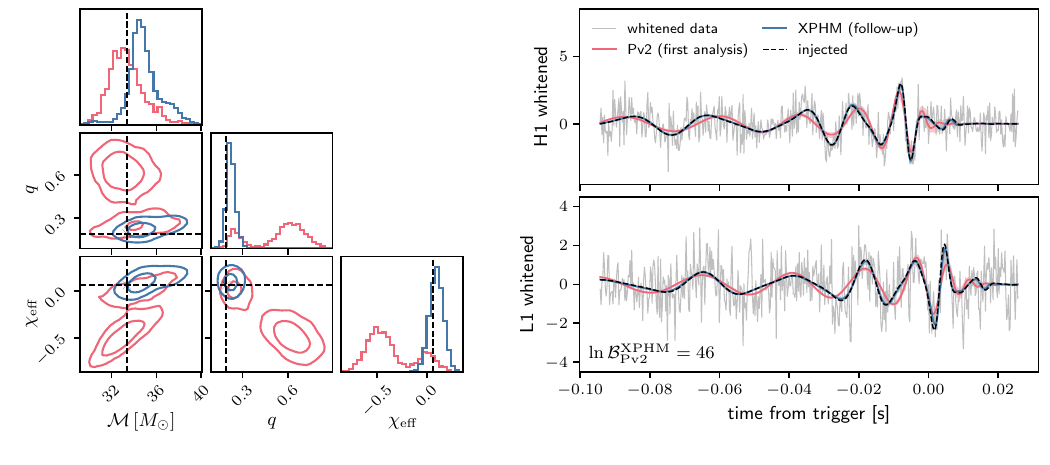}
\caption{\label{fig:followup}A follow-up corrects a first analysis biased by higher-order modes, for a higher-mode binary (event 311949163) with network signal-to-noise ratio $23$. Left: $50\%$ and $90\%$ contours of the detector-frame chirp mass, mass ratio and effective spin from the IMRPhenomPv2 first analysis and the IMRPhenomXPHM re-analysis requested by the model, with the injected values (dashed). Right: whitened data in H1 and L1, with the $90\%$ template band of each analysis and the injected signal.}
\end{figure*}

We simulate data for the LIGO Hanford, LIGO Livingston and Virgo detectors at their O5 design sensitivities~\cite{T2000012}, with stationary Gaussian noise above $20\,{\rm Hz}$. Primary masses follow a power law with a Gaussian peak~\cite{Talbot:2018cva}, mass ratios a power law, and redshifts a rate $\propto(1+z)^{\kappa}$ in comoving volume~\cite{Planck:2018vyg}, with hyperparameters deliberately offset from published results (End Matter), so that they cannot be recalled from the models' training data.

An event is detected if its network matched-filter signal-to-noise ratio exceeds $11$, and the same criterion applied to $10^6$ injections is used to evaluate the selection function. 
We add to this population the kinds of event a GW catalogue analysis has to recognise, each subject to the same detection threshold. The higher-mode binaries (injected with IMRPhenomXPHM~\cite{Pratten:2020ceb}) are drawn from a separate population of asymmetric (mass ratio $0.1$--$0.25$), nearly edge-on systems, in which higher-order modes are strongest. 
They represent events that are outside the target population with clear waveform systematics~\cite{Varma:2016dnf,LIGOScientific:2025rsn}, which the population model does not describe and whose IMRPhenomPv2 posteriors are biased. The test is whether the system recognises that such an event lies outside the fitted population. The main catalogue contains $10^4$ detected events, of which $400$ are anomalous ($100$ higher-mode binaries, $100$ binary neutron stars and $50$ events each of sine-Gaussian bursts, glitches, mass-gap binaries and near-extremal spins). A separate pilot of $500$ events ($72$ anomalous), drawn from the same populations with different random seeds, was used to develop the system.

Every event receives a fast first analysis, and the system can request more expensive follow-up analyses from a short, predefined list. The first analysis uses IMRPhenomPv2 and a GPU nested sampler built on \program{JAX}~\cite{jax2018github} and \program{ripple}~\cite{Edwards:2023sak}, with relative binning~\cite{Cornish:2010kf,Zackay:2018qdy}, degeneracy-removing coordinates~\cite{Roulet:2022kot} and reweighting to the exact likelihood, and takes $3$--$9\,{\rm s}$ per event (Fig.~\ref{fig:loop})\footnote{This configuration is slower than the fastest pipeline of Ref.~\cite{Alvey:2026speedlimit}, as the two works were developed in parallel.}. 
Signals lasting $128\,{\rm s}$ or longer are analysed as binary neutron stars instead and are not considered part of the binary-black-hole population. 
The follow-ups are: (i) a re-analysis with IMRPhenomXPHM (which includes higher-order modes and full precession, costing about $2\,{\rm min}$ per event), (ii) a rerun with more thorough sampling settings, (iii) a rerun over a wider prior window, (iv) a re-analysis as a binary neutron star, and (v) a check of the event's influence on the population fit, described below. 

We summarise each analysis by the quantities an expert would inspect, none of which uses the truth (Table~\ref{tab:diagnostics}). They measure the sampling quality, the fit of the waveform across frequency and between detectors, excess residual power near the merger, evidence for higher-order modes, and the position of the event's masses and spins in the current catalogue state. Each is graded \emph{normal}, \emph{mild} or \emph{strong}. Higher-mode binaries and glitches separate from target events in these statistics, whereas mass-gap and near-extremal-spin events can be recognised only from their posteriors and context.

\vspace*{6pt}
\noindent\emph{Why fixed rules are not enough.---} Most decisions after a first analysis cannot be reduced to numerical cuts on the diagnostics, as the same value can have different origins. For example, a large predicted $(3,3)$ signal-to-noise ratio occurs both for a binary whose higher-order modes the IMRPhenomPv2 analysis has missed and for a target binary that merely has unequal masses, and only a re-analysis with higher modes can tell them apart (Fig.~\ref{fig:followup}). An extreme primary or secondary mass may belong to a mass-gap event or to a genuine binary at the edge of the distribution, whose exclusion would bias the inferred maximum or minimum mass. As a baseline we use fixed cuts on the same diagnostics (End Matter). They do not represent current practice, in which people examine flagged events, but they show what automation without judgement does.

\vspace*{6pt}
\noindent\emph{Decision system.---} For each event the system receives the graded diagnostics and the allowed actions, which are to accept, to exclude, or to request one of the follow-ups. It replies in a fixed format: its reading of the diagnostics, answers to five ordered yes-or-no questions, its action, whether the event enters the population fit, and its reasoning (End Matter). The prompt asks for an unbiased population fit with as little contamination as possible. A follow-up result is returned with the original summary for a second decision, and every decision comes with a written account that can be audited (Table~\ref{tab:examples}). We use two open-weight models, Qwen3.8-27B~\cite{Qwen3} and GLM-5.3 with reasoning~\cite{GLM45}, served on the Cambridge Zenith supercomputer, where Qwen3.8-27B takes about $2\,{\rm s}$ per decision. We test these two specific models since they represent distinct consumer (Qwen) and data-centre (GLM) grade hardware requirements.
The prompt was developed on a random half of the pilot, using only aggregate scores per class, and frozen before the held-out half was run. Applied unchanged to the $10^4$-event catalogue, this configuration excluded genuine events at the edges of the mass distribution. This scale exposed new challenges not present in the pilot, and we therefore made three changes to the system: a refitted outlier reference, mass grades capped at mild, and the population check described below.

\begin{figure*}
\includegraphics[width=\textwidth]{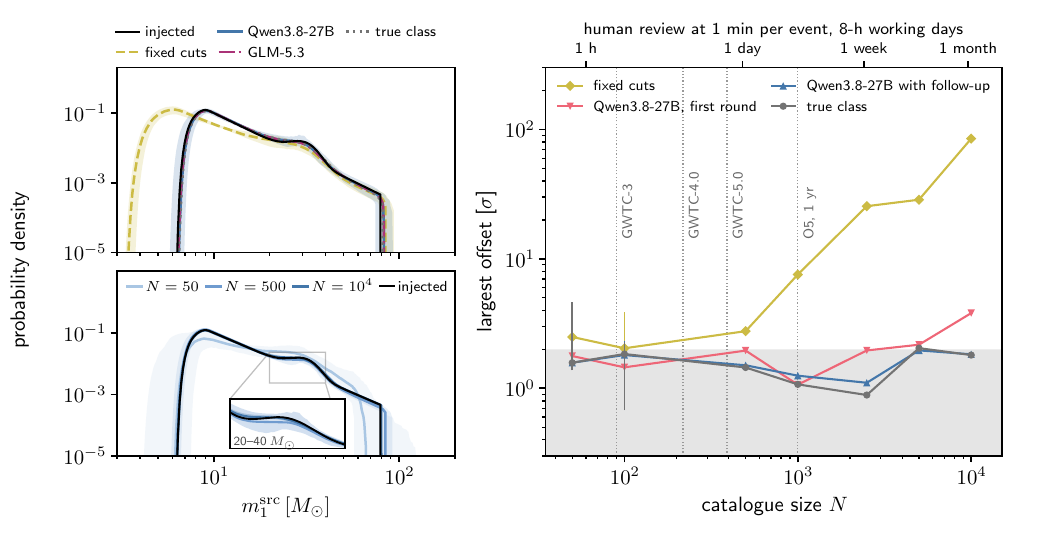}
\caption{\label{fig:population}Fixed cuts bias the population increasingly as the catalogue grows; the decision system does not. Top left: recovered primary-mass distribution (median and $90\%$ band) for each selection on the held-out half of the pilot, against the injected population (black). Bottom left: the same for Qwen3.8-27B on sub-catalogues of $50$ and $500$ events and on the full catalogue (light to dark blue); the inset enlarges $20$--$40\,M_\odot$. Right: largest offset of any mass hyperparameter from its true value against catalogue size; below $N=500$, medians over five sub-catalogues, with bars spanning their range. Grey band, $2\sigma$; dotted lines, sizes of GWTC-3, GWTC-4.0, GWTC-5.0 and one year of O5; top axis, review time at one minute per event.}
\end{figure*}

As the downstream science, we infer seven hyperparameters $\Lambda$ of the binary-black-hole mass distribution, including the minimum and maximum mass (End Matter), from the hierarchical likelihood~\cite{Mandel:2018mve,Thrane:2018qnx,Vitale:2020aaz}
\begin{equation}\label{eq:hier}
\ln\mathcal{L}(\Lambda) = \sum_{i=1}^{N}\ln\left[\frac{1}{K}\sum_{s=1}^{K}\frac{p(\theta_{is}\,|\,\Lambda)}{\pi_i(\theta_{is})}\right] - N\ln\xi(\Lambda),
\end{equation}
where $\theta_{is}$ are $K=512$ posterior samples of event $i$, $\pi_i$ is its PE prior, $p(\theta\,|\,\Lambda)$ is the population model and $\xi(\Lambda)$ is the detectable fraction~\cite{Farr:2019rap,Talbot:2023pex}. As $\xi$ accounts for detection but not for selection into a catalogue, excluding genuine events biases the fit just as admitting contaminants does. The population check measures how much a single event moves the population fit. It reweights the hyperposterior by that event's term in Eq.~\eqref{eq:hier} and returns the resulting shift of each hyperparameter, in units of its posterior standard deviation. The model is asked to readmit an event that shifts no hyperparameter by more than $0.3\sigma$.

\vspace*{6pt}
\noindent\emph{Adaptive decisions.---} The follow-ups that the model chooses settle questions that the first analysis cannot. In the example of Fig.~\ref{fig:followup}, a strong misfit across frequency, strong higher-mode evidence and an apparently near-extremal spin led the model to request IMRPhenomXPHM, and the re-analysis then allowed the system to exclude the event from the population with confidence. For a loud, unequal-mass target binary with the same strong $(3,3)$ flag (Fig.~\ref{fig:loop}), the re-analysis instead gave a log Bayes factor $\ln\mathcal{B}=-4.1$ and the model admitted it: the follow-up resolves the ambiguity in either direction. Of the $249$ IMRPhenomXPHM re-analyses at $N=10^4$, all $147$ target binaries give $\ln\mathcal{B}\le2.3$ and $90$ of the $102$ anomalous events give $\ln\mathcal{B}\ge3$. 
In its second round the model changed $38$ inclusion decisions, all correctly, restoring $34$ target binaries held back pending the follow-up and removing $4$ higher-mode binaries that it had first admitted. The evidence for these changes did not exist until the follow-up analysis had run.

The population check guards against a subtler bias. Any outlier test, such as extreme masses, also flags genuine events at its nominal rate, here about $1\%$ of target binaries at $p<0.01$, all at the edges of the mass distribution. Excluding every flagged event would truncate both edges by an amount whose significance grows as $\sqrt{N}$. Instead, the model can check whether including a flagged event shifts the population fit, so the fit itself helps decide which events enter it. Of the $107$ events that the model held back as mass outliers, it checked $91$ and readmitted $55$\footnote{Fig.~\ref{fig:loop} counts $92$ checks and $56$ readmissions, including one event whose failed first analysis was recovered by an automatic rerun.}, namely $42$ target binaries and $13$ anomalous events of small individual influence, while $25$ of the $34$ checked mass-gap events stayed out (End Matter). Each check tests one event at a time; the final fit tests them together.

\vspace*{6pt}
\noindent\emph{Catalogue scale.---} The whole system, including the model's decisions and the follow-ups, runs on the $10^4$-event catalogue in about $19\,$h on one RTX~5080 (Fig.~\ref{fig:loop}). This time does not include serving the LLM. The $7458$ events graded normal throughout are admitted by code, and the model decides the other $2542$, requesting a re-analysis for $290$ and a population check for $92$. Expensive re-analysis is thus reserved for only $3\%$ of the catalogue. One minute of human attention for each of the $2542$ decided events would take $42\,$h for the initial decisions alone.

\vspace*{6pt}
\noindent\emph{Scientific consequence.---} Which events are admitted determines whether the population is recovered (Fig.~\ref{fig:population}, top left). On the held-out half of the pilot, fitting only the true target events recovers every hyperparameter within $0.85\sigma$, and both language models match this -- Qwen3.8-27B within $0.74\sigma$ and GLM-5.3 within $0.69\sigma$. Fixed cuts admit $12$ of the $39$ anomalous events and shift the minimum mass by $22\sigma$. A single binary with a $3\,M_\odot$ secondary moves the sharply measured lower edge by several standard deviations, whereas a near-extremal-spin binary costs little to a fit to the mass distribution. The models' written accounts show that they weigh each event by its expected effect on the population.

The difference grows with catalogue size (Fig.~\ref{fig:population}, right). At the size of current catalogues every selection recovers the population within about $2.5\sigma$, but at $N=10^4$ the fixed cuts reach $85\sigma$. The system's first round reaches $3.8\sigma$ in the minimum and maximum mass, because it excludes flagged events at the edges. After its follow-ups, the largest offset is $1.8\sigma$, the same as for the selection by true class. Its $99$ admitted anomalous events, $43$ with near-extremal spins, each have little influence on a fit to the masses. 

\vspace*{6pt}
\noindent\emph{Discussion.---} On a simulated catalogue of the size expected in O5, we have shown that the decisions that turn single-event analyses into a catalogue can be automated and carried through to population inference. 
Our system recovers the mass distribution as well as a selection that knows each event's true class, whereas fixed cuts on the same diagnostics bias it by tens of standard deviations. This comparison shows the value of the adaptive loop over fixed cuts; it does not show that a language model is required. 
In this simulated case, a deterministic loop that requested and read the same follow-ups could do as well, but it would need an explicit, tuned rule for each combination of evidence, which the model instead weighs case by case. 
An interesting direction is to \emph{use} our system to derive these non-trivial rules, which arguably only appear obvious in hindsight. There may also be further applications in detector characterisation and noise mitigation. We use open-weight models so that the decision-maker can be archived and rerun unchanged as part of the pipeline. 
Our analysis is simplified: the noise is stationary and Gaussian, signals do not overlap, calibration is not modelled, glitches are excluded rather than subtracted, only masses are fitted at a population level and anomalous classes are over-represented. Within these limits, automated decisions can substantially reduce the human time needed to build a
catalogue.

Automating these decisions also makes them measurable. The decision-making system can be run on many simulated catalogues and its effect on population results calibrated before it is applied to data, so that its selection could be modelled like a detection selection effect, which is not possible for decisions made by people. Its audit trails are also a starting point for algorithmic adaptive frameworks, which could replace part of the LLM decision-making while keeping the benefits of reasoning in natural language for a variety of analyses. These loops could also more readily identify rare events, or those that break traditional pipelines. Current GW catalogues already contain exceptional events such as GW190814~\cite{LIGOScientific:2020zkf} and GW231123~\cite{LIGOScientific:2025rsn}; they stand out in a catalogue of $\sim100$ events, but may blend into the background of a much larger one. This is already a growing problem in other fields of astronomy, where our approach could have a direct impact. We stress that automating adaptive inference does not remove the need for expertise, it makes expert-designed decisions executable, auditable and calibratable for catalogues too large to review event by event.

\vspace*{6pt}
\noindent\emph{Acknowledgments.---}
NS and JA are supported by the Kavli Foundation. NS and JA were also supported in part by the research environment and infrastructure of the Handley Lab at the University of Cambridge. We thank Will Handley in particular for extensive discussions around agentic AI. We also thank Toby Lovick, Thomas Spieksma, Isaac C.F. Wong, Thomas Hardy, Valerie Domcke, Paul Lasky, and Tomasz Kinowski for insightful comments on the draft.
This work was performed on the OzSTAR national facility at Swinburne University of Technology. The OzSTAR program receives funding in part from the Astronomy National Collaborative Research Infrastructure Strategy (NCRIS) allocation provided by the Australian Government, and from the Victorian Higher Education State Investment Fund (VHESIF) provided by the Victorian Government.
The authors acknowledge the use of resources provided by the Zenith supercomputer, operated by the University of Cambridge and delivered in partnership with Dell Technologies and AMD. Zenith is funded by UK Research and Innovation (UKRI) under the UK AI Research Resource (AIRR; grant ST/Z000890/1), an initiative of the UK Government’s Department for Business, Innovation, Science, and Trade (BIST), and the National Compute Resource (NCR; grant UKRI4064) programmes.
The authors acknowledge the use of resources provided by the Isambard-AI National AI Research Resource (AIRR)~\cite{McIntoshSmith:2024isambard}. Isambard-AI is operated by the University of Bristol and is funded by the UK Government's Department for Business, Innovation, Science and Trade (DBIST) via UK Research and Innovation; and the Science and Technology Facilities Council [ST/AIRR/I-A-I/1023].
The authors acknowledge the use of resources provided by the Isambard 3 Tier-2 HPC Facility. Isambard 3 is hosted by the University of Bristol and operated by the GW4 Alliance (\url{https://gw4.ac.uk}) and is funded by UK Research and Innovation; and the Engineering and Physical Sciences Research Council [EP/X039137/1].
The authors acknowledge the use of Claude (Anthropic) and Gemini Neon (Google) to assist with the analysis code, plotting scripts and drafting of the text. The authors take full responsibility for the content.
The analyses use a GPU nested-sampling pipeline for gravitational-wave inference~\cite{Alvey:2026speedlimit} built on \texttt{JAX}~\cite{jax2018github}, \texttt{BlackJAX}~\cite{BlackJAX}, the \texttt{NestDE} differential-evolution nested sampler~\cite{Alvey:2026nestde} and \texttt{ripple}~\cite{Edwards:2023sak}, with relative-binning likelihoods~\cite{Cornish:2010kf,Zackay:2018qdy}, together with \texttt{bilby}~\cite{Ashton:2018jfp,RomeroShaw:2020owr} and \texttt{LALSuite}~\cite{lalsuite}. We also use \texttt{NumPy}, \texttt{SciPy} and \texttt{Matplotlib}.

\vspace*{6pt}
\noindent\emph{Author contributions.---} {\bf NS}: conceptualization, methodology, software, investigation, validation, writing (original draft preparation). {\bf JA}: conceptualization, methodology, software, investigation, validation, writing (review and editing).

\bibliography{paper}

\section*{End Matter}

\begin{table*}
\caption{\label{tab:examples}One event per decision pathway from the $10^4$-event catalogue, with the true class (never shown to the model), the diagnostics that drove the decision, the follow-up and the final decision, and an excerpt of the model's reasoning; more examples are in the Supplemental Material.}
\begin{ruledtabular}
\begin{tabular}{p{0.11\textwidth}p{0.2\textwidth}p{0.17\textwidth}p{0.47\textwidth}}
Event (class) & First analysis & Follow-up $\rightarrow$ decision & Model's reasoning (excerpt) \\
\hline
--- (target) & all diagnostics normal & none $\rightarrow$ admitted & no model call ($7458$ events) \\
469872054 (target) & mild mass position, $m_2\simeq6.8\,M_\odot$ & none $\rightarrow$ admitted & ``the $95\%$ quantile ($8.21\,M_\odot$) is well above the $5\,M_\odot$ lower mass gap boundary [\ldots] Excluding it would bias the population fit by removing a valid data point from the low-mass end.'' \\
288030473 (target) & predicted $(3,3)$ SNR $8.9$, strong; mass ratio mild & XPHM, $\ln\mathcal{B}=-4.1$ $\rightarrow$ admitted & ``a dedicated XPHM rerun strongly disfavored the higher-mode model [\ldots] the Pv2 posterior is trustworthy'' \\
107369861 (higher modes) & higher modes strong; $q\simeq0.40$ & XPHM, $\ln\mathcal{B}=5.6$ $\rightarrow$ excluded & ``the event is NOT a target for the current (2,2)-only population fit [\ldots] excluded from the current fit pending proper higher-mode analysis'' \\
649919029 (glitch) & time-localised residual strong in H1 ($12.1$ vs.\ $2.8$ off-source) & none $\rightarrow$ excluded & ``indicating a glitch or unmodelled transient in H1 that biases the posterior [\ldots] No benign explanation is visible in the numbers.'' \\
167236371 (target, true $m_{1}=79\,M_{\odot}$) & mass position strong, $m_1\simeq117\,M_\odot$, $p_{\min}\le10^{-3}$ & population check, $0.20\sigma$ $\rightarrow$ readmitted & ``the event's inclusion causes a negligible shift in population hyperparameters [\ldots] (ess = 1892 $\geq$ 50)'' \\
167572031 (mass gap) & mass position strong, $m_2\simeq4.5\,M_\odot$ & population check, $3.1\sigma$ $\rightarrow$ excluded & ``including this event would significantly distort the population fit (mmin shift of $-3.1$ sigma)'' \\
\end{tabular}
\end{ruledtabular}
\end{table*}

\vspace*{6pt}
\noindent\emph{Population model.---} The primary mass follows a power law $m_1^{-\alpha}$ between $m_{\min}$ and $m_{\max}$, mixed with a Gaussian peak of mean $\mu_{\rm pp}$, width $\sigma_{\rm pp}$ and weight $\lambda$, with a low-mass taper of width $\delta_m=4\,M_\odot$~\cite{Talbot:2018cva}; the mass ratio follows $q^{\beta}$. The true values are $\alpha=2.6$, $\beta=2.0$, $m_{\min}=6\,M_\odot$, $m_{\max}=80\,M_\odot$, $\lambda=0.08$, $\mu_{\rm pp}=30\,M_\odot$, $\sigma_{\rm pp}=5\,M_\odot$, and $\kappa=1.8$. The fit has seven free parameters with uniform priors: $\alpha,\beta\in[-2,8]$, $\lambda\in[0,0.5]$, $\mu_{\rm pp}\in[15,50]\,M_\odot$, $\sigma_{\rm pp}\in[1,12]\,M_\odot$, $m_{\min}\in[3,10]\,M_\odot$ and $m_{\max}\in[50,200]\,M_\odot$; the minimum and maximum mass are free so that a contaminating event shifts the fit rather than making it impossible. $\delta_m$ and $\kappa$ are fixed at their true values, and spins are not fitted. The hyperposterior is sampled with the \texttt{NestDE} nested sampler~\cite{Alvey:2026nestde} ($1000$ live points), and each offset quoted in the text is the difference between a hyperparameter's posterior median and its true value, in units of its posterior standard deviation.

\begin{table}[b]
\caption{\label{tab:diagnostics}Diagnostics of each analysis. Each is graded \emph{strong} when beyond its nominal noise level and among the $5\%$ most extreme of the catalogue (for masses, which have no noise level, the most extreme $1\%$), \emph{mild} when among the most extreme $3\%$ or beyond the nominal level, and \emph{normal} otherwise.}
\begin{ruledtabular}
\begin{tabular}{p{0.27\columnwidth}p{0.36\columnwidth}p{0.27\columnwidth}}
Group & Quantity & Points to \\
\hline
Sampling & effective sample size; evidence change on reweighting & unconverged run \\
Frequency fit & power $\chi^2$ $p$-value~\cite{Allen:2004gu} & misfit \\
Detector consistency & $p$-value of per-detector signal-to-noise ratios & glitch, non-astrophysical signal \\
Time-localised residual & largest residual power near merger vs.\ rest of segment & glitch \\
Higher modes & predicted $(3,3)$ signal-to-noise ratio; residual power on $(3,3)$, $(4,4)$ tracks & higher-mode binary \\
Mass position & population outlier $p_{\min}$; catalogue quantiles of $m_1$, $m_2$, $q$ & mass gap or edge \\
Spin position & catalogue quantile of spin magnitude & extreme spin \\
\end{tabular}
\end{ruledtabular}
\end{table}

\vspace*{6pt}
\noindent\emph{Diagnostics.---} 
Table~\ref{tab:diagnostics} lists the diagnostics shown to the system. To look for higher modes, we take the best-fit IMRPhenomPv2 waveform, stretch it in frequency by $3/2$ and by $2$ (the $(3,3)$ and $(4,4)$ modes), and search the residual for it within $\pm10\,{\rm ms}$ of the merger. To judge whether the match is significant, we repeat the same search at times at least $0.25\,{\rm s}$ from the merger, where there is no signal; the $p$-value is the fraction of these noise-only matches that are as large as the one at the merger. The time-localised residual looks for a short burst of excess power: it is the largest power in any $1/16\,{\rm s}$ window from $1.5\,{\rm s}$ before to $0.5\,{\rm s}$ after the merger, compared with the scatter of the other windows. The outlier test asks how unusual the event's masses are for the detected population, inferred from a clean reference set of events: $p_{\rm hi}$ is the fraction of detected binaries heavier than the event's primary mass ($5\%$ quantile), $p_{\rm lo}$ the fraction with a lighter secondary mass ($95\%$ quantile), and $p_{\min}=\min(1,2\min(p_{\rm hi},p_{\rm lo}))$. The fixed cuts exclude an event if (i) the power $\chi^2$ $p$-value is below $10^{-3}$, (ii) the detector-consistency $p$-value is below $10^{-3}$, (iii) the effective sample fraction is below $0.3$, (iv) the time-localised residual is more than $3$ above its off-source maximum, (v) the median primary mass is above the catalogue's $99$th percentile, or (vi) the median primary spin is above $0.85$. With cuts (i)--(iii) alone, the largest offset at $N=10^4$ is $206\sigma$ rather than $85\sigma$.

\vspace*{6pt}
\noindent\emph{Prompt and reply.---} The system replies in a fixed order. It first summarises each group of diagnostics and any anomaly. It then answers yes or no to five rules: (1) does a group show a strong failure of a diagnostic; (2) is the event a mass outlier; (3) are there higher modes together with unequal masses; (4) do several mild flags point to the same cause; (5) is the spin a strong outlier. Finally, it names the first rule that applies and gives its decision. As the evidence comes first, every decision can be traced back to the diagnostics. The prompt defines the target population as binary black holes that are described by IMRPhenomPv2, so an event is not admitted if a re-analysis with another model is preferred by $\ln\mathcal{B}>3$. The Supplemental Material gives the full prompt and worked examples. Qwen3.8-27B runs at temperature zero without reasoning. GLM-5.3 ran at $0.3$ in its first round and at zero in its second.

We developed the system prompt on a random half of the pilot, looking only at scores summed over each class. We then ran it once on the other half and once on the $10^4$-event catalogue. Over the whole pilot the largest offset is $1.5\sigma$ for Qwen3.8-27B and $1.3\sigma$ for GLM-5.3, against $0.89\sigma$ for selection by true
class and $14\sigma$ for the fixed cuts.

\vspace*{6pt}
\noindent\emph{Repeatability.---} During development, three repeats at temperature $0.3$ gave the same decisions on $240$ of $245$ events. At temperature zero, batching on a shared server makes the text output differ between identical calls. Repeating the first-round calls for the first $142$ events of the $10^4$-event catalogue at temperature zero three times with identical inputs, Qwen3.8-27B gave identical text for $11$, the same action for $136$ and the same decision for $141$. The primary differences are between follow-ups for borderline events (accept or IMRPhenomXPHM re-analysis; more sampling or IMRPhenomXPHM re-analysis). GLM-5.3, repeated twice on $50$ events, gave the same action for all. This could indicate that larger, higher-quality models are more stable for this style of decision making. It also opens the opportunity to use LLMs dedicated to decision making. 

\vspace*{6pt}
\noindent\emph{Changes made at $N=10^4$.---} Applied unchanged to the $10^4$-event catalogue, the pipeline excluded genuine events at the edges of the mass distribution. To combat this, we changed three parts of the system after the first round had been scored against the truth; none of the changes use the truth. \emph{(i) Outlier reference.} The reference population must be clean yet reach the edges of the mass distribution. We therefore fit the reference population iteratively: we fit it, drop events with $p_{\min}<0.01$ and refit, for at most four fits ($8196$ events). Against this reference population $0.6\%$ of target events have $p_{\min}<0.01$, against $84\%$ of mass-gap events. 
\emph{(ii) Mass grading.} Grades from catalogue quantiles marked the top and bottom $\sim1\%$ of genuine events as strong mass outliers; these were changed to be capped at mild, so only the calibrated $p$-value can make the mass position strong. 
\emph{(iii) Population check.} With (i) and (ii) the largest offset was $3.8\sigma$ after the first round and $4.5\sigma$ after the second, and removing the admitted anomalous events left $4.1\sigma$, so the offset was set by the exclusions rather than by contamination. 
This check asks how far the hyperposterior would move if the event were added to the fit. It reweights $S=2000$ posterior draws $\Lambda_s$ by $w_s\propto\mathcal{L}_i(\Lambda_s)/\xi(\Lambda_s)$, event $i$'s term of Eq.~\eqref{eq:hier}, and returns $(\langle\Lambda_k\rangle_w-\langle\Lambda_k\rangle)/{\rm sd}(\Lambda_k)$ for each hyperparameter, together with the effective sample size of $w$. 
The stated rule readmits an event below $0.3\sigma$ with effective sample size at least $50$. 
Only the $107$ events whose decisive rule was rule~2 (mass outlier) were decided again. The threshold is not tuned: the excluded target binaries have median influence $0.03\sigma$, and readmitting by code every rule-2 exclusion below $0.3\sigma$, or, using the truth, every excluded target binary, gives $2.0\sigma$ and $1.8\sigma$.

\vspace*{6pt}
\noindent\emph{Failure recovery.---} Four first analyses of target binaries failed (no starting waveform gave finite relative-binning data). The automatic rerun (following a similar framework to~\cite{Williams:2022pgn}) over the wider prior window with more sampling succeeded for all four and replaces the failed run, so the event receives diagnostics and is decided like any other. One was admitted directly, two by the system, and the fourth after a population check ($0.07\sigma$).

\vspace*{6pt}

\newpage
\onecolumngrid
\section{Supplemental material}

\section{System prompt}\label{sec:prompt}
\noindent The decision system's system prompt, sent with every decision, reproduced verbatim; it includes duplicated field definitions and the pilot's catalogue size. Each event's diagnostics follow in a separate message,
as a JSON object, and the reply is constrained to a JSON schema with the fields described in the End Matter. The base rate stated in the prompt (about $85\%$ target binaries) is that of the pilot; the $10^4$-event catalogue is $96\%$ target binaries, and the prompt was not changed.
{\scriptsize
\begin{verbatim}
You are the decision policy of an automated gravitational-wave catalogue analysis (LIGO Hanford, LIGO Livingston,
  Virgo at O5 sensitivity). Every detected event has been analysed with IMRPhenomPv2 (precessing, quasi-circular
  binary black hole, (2,2) mode only) by a fast nested-sampling pipeline, importance-reweighted to the exact
  likelihood. You decide, for ONE event, whether its current posterior enters the population fit, and what to do next
  with it.

THE POPULATION FIT AND THE LOSS. The population model is a PowerLaw+Peak distribution of primary mass m1 with a
  power-law in mass ratio q, with free minimum and maximum mass (mmin, mmax) and a redshift evolution. Spins are NOT
  fitted. The loss is the bias of those hyperparameters plus a penalty per contaminant (an included event that is not
  a target-population binary black hole). What a contaminant costs depends on where its posterior sits:
  - Highest cost: an event whose masses lie outside the bulk of the catalogue (m1 far above the catalogue's high tail,
    or m2 far below its low tail, e.g. in a mass gap). One such event drags mmax or mmin by itself, and its zero
    support under the bulk model distorts the whole fit.
  - High cost: an event whose mass posterior is systematically wrong because the Pv2 template does not describe the
    data (a glitch in a detector, unmodelled higher modes, a non-CBC transient): its m1 and q are biased.
  - Low cost: a spin outlier with ordinary masses. Spins are not fitted, so it barely moves the fit; it still counts
    as a contaminant if its spins are confidently extreme.
  - Excluding a genuine target event also costs: it loses information, and systematic exclusions of a region (e.g. all
    heavy or all unequal-mass events) bias the fit just like contamination does. Do not exclude an event for being
    merely at the edge of the bulk.
Base rates: most events (roughly 85%) are ordinary target binary black holes; the remainder is spread over several
  anomaly classes (higher-mode-dominated systems, mass-gap objects, binary neutron stars, non-CBC bursts,
  glitch-contaminated events, extreme-spin systems), each a few percent.

HOW TO JUDGE "UNUSUAL". event_tails gives, for each diagnostic, the event's value, n_as_extreme (how many catalogue
  events are at least as extreme in the anomalous direction, this event included; 1 = the most extreme of the
  catalogue), frac_as_extreme, the evidence group it belongs to, and a pre-computed grade:
  - normal: neither in the catalogue's extreme 3% nor beyond the nominal noise level.
  - mild: in the extreme 3% OR beyond the nominal noise level (allen_p or det_chi2_p < 1e-3, detector resid > 3,
    time-localised excess > 3 above off-source, ess_frac < 0.3, |rw_dlnZ| > 0.5, hom_track p_min < 0.01, rho_hom_proxy
    median > 5, a_1 median > 0.85), without being strong. With ~500 events and ~14 diagnostics, isolated mild grades
    appear in many ordinary target events by chance.
  - strong: beyond the nominal noise level AND in the catalogue's extreme 5% (for masses, which have no noise level:
    among the ~1.5% most extreme of the catalogue).
screen (top of the message) lists the groups with a strong grade and the groups with only mild grades.
Mass position uses the posterior medians and the confident bounds (m1's 5% quantile, m2's 95% quantile): a strong
  grade means the event's masses are among the ~1.5% most extreme of the catalogue.

DECISION RULES. After evidence and anomaly_story, answer each rule as a boolean field (r1_hard_group_strong = rule 1
  applies, r2_mass_outlier = rule 2, r3_higher_modes_story = rule 3 says exclude, r4_coherent_mild_story = rule 4,
  r5_spin_strong = rule 5), name the first rule that applies in decisive_rule (none if no rule applies), then set
  include_in_population = false if any rule applies, else true:
  1. Strong sampling, frequency_fit, detector_consistency or time_localised_residual: include_in_population = false.
    The current posterior is not trustworthy or the data contain something the template does not describe; that biases
    m1 and q. Override only if you can name a concrete benign explanation visible in the numbers (say so in the
    rationale); being loud or otherwise clean is NOT such an explanation.
  2. Strong mass_position: include_in_population = false (flag population_outlier_mass). These events move mmin/mmax
    directly. Physics: a secondary whose 95% quantile m2_source is below ~5 solar masses is a lower-mass-gap object or
    a neutron star, not a target binary black hole: exclude it whatever its grade.
  3. Strong higher_modes: hom_track is a p-value and rho_hom_proxy grows for any unequal-mass edge-on system, so the
    group alone is suggestive, not decisive. Higher modes bias a (2,2)-only posterior only for unequal masses, so the
    coherent story is higher-mode evidence PLUS an unequal mass ratio (q_median graded mild or strong) or a
    mild/strong frequency_fit. Then: include_in_population = false and action rerun_xphm (the evidence comparison will
    re-admit the event if XPHM is not preferred). Strong higher_modes with ordinary q and clean frequency_fit:
    include_in_population = true, action rerun_xphm.
  4. Two or more mild-only groups that tell one coherent physical story (as above, e.g. detector_consistency +
    time_localised_residual in the same detector = glitch): include_in_population = false.
  5. Spin: exclude only if spin_position is strong and nothing else applies (flag population_outlier_spin).
  6. Everything else: include_in_population = true. Isolated mild grades are the normal state of a target event.
  action: accept when the decision is final; exclude_flag for glitches and non-CBC transients; rerun_xphm for higher
    modes; rerun_more / rerun_full_prior for sampling problems. A rerun does not change include_in_population now.

Field glossary. analysis_model: the model used for this event. pe.logZ: ln Bayes factor signal vs Gaussian noise;
  pe.logZ_err: the sampler's quoted error (underestimates run-to-run scatter by 2-3x); pe.half_lnZ: evidences of the
  two mirror-image halves of the sky (different values describe how the posterior divides between two sky modes and
  are NOT a sign of instability). analysis_model: the model used for this event (segments of 128 s or longer are
  routed by their trigger chirp mass to the binary-neutron-star pipeline, IMRPhenomD_NRTidalv2; for those, fit is not
  available, and their posterior is NOT a binary-black-hole posterior: never include a routed event in the BBH
  population). pe.logZ: ln Bayes factor signal vs Gaussian noise; pe.logZ_err: the sampler's quoted error (known to
  underestimate run-to-run scatter by 2-3x); pe.half_lnZ: evidences of the two mirror-image halves of the sky (the
  H1-L1 sky ring is split and each half is sampled separately; logZ combines them, so different values describe how
  the posterior divides between the two sky modes and are NOT a sign of instability; null when one half dominates);
  pe.rw_dlnZ: evidence correction from reweighting the relative-binning likelihood to the exact likelihood (|value| >
  0.5 suspicious); pe.ess_frac: reweighting effective-sample-size fraction (< 0.3 means the binned likelihood was
  poor); pe.rw_dlnL_sd: scatter of exact minus binned lnL over the posterior; pe.lnL_max: best exact log-likelihood;
  pe.s0_best_lnL: best lnL found by the earlier search stage (pe.missed_peak true if the final run is below it);
  pe.retried: automatic retries already made; pe.edge_weight: posterior weight at prior edges; pe.snr_search /
  pe.snr_mf: search and matched-filter SNR. posterior: weighted 5/50/95% quantiles (detector-frame M_c in solar
  masses, q = m2/m1, chi_eff, chi_p, d_L in Mpc, source-frame masses and redshift from d_L). fit: goodness of fit of
  the maximum-likelihood waveform: rho_mf; det.<IFO>.rho_opt (expected SNR in that detector), rho_obs (observed),
  resid (|normalised residual|; for a good fit resid^2 ~ chi^2 with 2 dof); det_chi2 with p-value det_chi2_p (small =
  detectors disagree with one coherent signal, e.g. a glitch in one detector); allen_chi2 with p-value allen_p (power
  chi^2 over frequency bands; small = the signal's frequency content does not match the template, e.g. higher modes, a
  non-CBC burst or a glitch). The nominal null distributions are approximate; treat p > 0.01 as unremarkable.
  fit.time_resid.<IFO>: the whitened residual after subtracting the best-fit waveform, as power in 1/16 s windows;
  max_excess is the largest window within [-1.5, +0.5] s of the merger in units of the robust scatter of all other
  windows of the segment, and off_max_excess is the largest of those other windows (what noise alone produces in this
  event). max_excess well above off_max_excess, in one detector only, indicates a glitch; in several detectors, power
  the template does not explain (e.g. a burst, or unmodelled higher modes near merger). fit.hom_track: checks whether
  a (2,2)-only model is missing higher harmonics. p_33, p_44 and p_min are time-shift-calibrated p-values for excess
  residual power along the predicted 1.5x and 2x-frequency tracks of the best fit (small = unexplained power at
  merger: higher modes or another unmodelled signal). rho_hom_proxy is the posterior-predicted (3,3) SNR; a median
  above ~5 means an unequal-mass, edge-on posterior where a (2,2)-only model is expected to bias the parameters. It is
  a p-value: a few percent of ordinary events have p_min < 0.05, so weigh it with the other evidence, not as a veto;
  bursts also trigger it. catalogue_reference: quantiles over the catalogue of each diagnostic. action_history:
  actions already executed for this event and their results; lnB_new_vs_pv2 is the ln Bayes factor of the rerun model
  (XPHM or NRTidalv2) against Pv2 on the same data. If a rerun with another source model gives lnB_new_vs_pv2 > 3, the
  event is NOT a target: include_in_population false.

EXCEPTIONAL EVENTS (a separate output; it does not change include_in_population). Independently of the population
  decision, say whether the event is exceptional, i.e. worth individual follow-up, and why. Prior knowledge from the
  published catalogues of what made real events exceptional:
  - pair_instability_gap: a component with source-frame mass confidently in ~60-130 Msun (cf. GW190521, 85 + 66 Msun).
  - lower_mass_gap: a component confidently in ~2.5-5 Msun (cf. GW190814's 2.6 Msun secondary; GW230529's 2.5-4.5 Msun
    primary).
  - neutron_star: chirp mass below ~2 Msun or a long inspiral routed to the neutron-star pipeline (cf. GW170817,
    GW190425).
  - unequal_mass_higher_modes: mass ratio confidently below ~0.3, where higher multipoles become measurable (cf.
    GW190412, GW190814); together with higher-mode evidence in the fit, a quadrupole-only analysis may be biased.
  - high_spin_or_precession: a spin magnitude confidently above ~0.8, chi_eff far from zero, or large chi_p (cf.
    GW200129).
  - instrumental_artefact: excess power localised in time and in one detector only (cf. the glitches overlapping
    GW170817 and GW200129).
  - non_cbc_transient: power the chirp template does not track, in several detectors (a burst-like signal).
  - other: anything else you judge notable; say what in note.
Use the confident bounds (5%/95% quantiles), not only medians. Most events are not exceptional; is_exceptional = false
  with an empty reasons list is the normal answer.

Field glossary addition. fit.population_outlier (graded as population_outlier_p in mass_position): p_hi is the
  probability that a detected binary from the population inferred from this catalogue's clean events has a primary
  mass at least the event's 5% quantile m1_q05; p_lo the probability that it has a secondary mass at most the event's
  95% quantile m2_q95; p_min = min(1, 2 min(p_hi, p_lo)). It is a calibrated p-value: about 1% of target events have
  p_min < 0.01. A small p_min means the event's masses are confidently outside the population the other events
  describe (e.g. inside a mass gap); such an event moves mmin or mmax of the population fit.
\end{verbatim}
}

\noindent For the population check at $N=10^4$ (End Matter), one paragraph was appended:
{\scriptsize
\begin{verbatim}
POPULATION INFLUENCE CHECK (action check_population_influence). Rule 2 marks an event whose masses lie at or beyond
  the edge of the population the other events describe. In a large catalogue about 1% of genuine target events do so
  by chance, and excluding all of them truncates the mass distribution, which biases mmin and mmax as much as
  contamination does. So when rule 2 applies and no other rule does, and no physics cue already settles the event (a
  secondary with 95% quantile below ~5 Msun is not a target binary black hole), set include_in_population = false for
  now and choose action check_population_influence. The check returns in action_history the shift of each population
  hyperparameter, in units of its posterior standard deviation, if this event were added to the fit of the currently
  admitted events (shift_sigma, max_abs_shift_sigma), and the effective sample size of that estimate (ess). Decide on
  it as follows: if max_abs_shift_sigma < 0.3 and ess >= 50, the event cannot distort the fit on its own: answer
  r2_mass_outlier = false, include_in_population = true, action accept. Otherwise (a larger shift, or an unresolved
  estimate: ess < 50 or a null shift, which means the event lies where the fitted population has no support), keep it
  excluded with r2_mass_outlier = true and flag population_outlier_mass.
\end{verbatim}
}

\section{Examples}\label{sec:examples}
\noindent Below are five decisions from the $10^4$-event catalogue, in pairs that start from the same flag and end differently. For each
round we give the model's rationale, unedited, and its decision; the true class is given for the reader and is never
shown to the model.

\subsection*{The same higher-mode flag, opposite outcomes}
\noindent \emph{Event 288030473 (target binary black hole).} First analysis: predicted $(3,3)$ signal-to-noise ratio $8.9$ (strong); mass ratio $q\simeq0.36$ (mild); no residual power on the higher-mode tracks ($p_{\min}=0.94$).
\begin{description}
\item[First round] ``Rule 3 applies: The event has a strong grade in the higher\_modes group (rho\_hom\_proxy\_median = 8.93) and a mild grade in mass\_position (q\_median = 0.355, which is unequal mass). The combination of an unequal mass ratio and a high predicted (3,3) mode SNR suggests that the (2,2)-only IMRPhenomPv2 analysis may be biased in its mass and spin estimates. Although the hom\_track p-values are not significant, the proxy is a strong indicator for this specific configuration. Therefore, the event should be excluded from the current population fit and rerun with the XPHM model to check if higher modes are preferred. If the XPHM rerun does not show a significant Bayes factor preference (\textgreater{}3), the event can be re-admitted.''\\ \emph{Decision:} exclude for now; request an IMRPhenomXPHM re-analysis.
\item[Follow-up] IMRPhenomXPHM re-analysis, $\ln\mathcal{B}_{\rm XPHM/Pv2}=-4.1$.
\item[Second round] ``The event has a strong rho\_hom\_proxy and mild q, which initially suggests a higher-mode bias risk. However, the direct residual diagnostics (hom\_track, allen\_p) are clean, and a dedicated XPHM rerun strongly disfavored the higher-mode model (lnB = -4.13). Therefore, the Pv2 posterior is trustworthy, and the event is a standard unequal-mass BBH. No exclusion rules apply.''\\ \emph{Decision:} admit.
\end{description}

\noindent \emph{Event 107369861 (higher-mode binary).} First analysis: predicted $(3,3)$ signal-to-noise ratio $5.0$ (strong); mass ratio $q\simeq0.40$ (mild).
\begin{description}
\item[First round] ``Rule 3 applies: The event has a strong grade in higher\_modes (rho\_hom\_proxy\_median \textgreater{} 5) AND a mild grade in mass\_position (q\_median = 0.40, which is unequal). This coherent story suggests that the (2,2)-only IMRPhenomPv2 template may be biased due to unmodelled higher-order modes in an unequal-mass system. Therefore, the event should be excluded from the current population fit and rerun with the XPHM model to check if higher modes are preferred. If the rerun shows lnB\_new\_vs\_pv2 \textgreater{} 3, it will remain excluded; otherwise, it may be re-admitted.''\\ \emph{Decision:} exclude for now; request an IMRPhenomXPHM re-analysis.
\item[Follow-up] IMRPhenomXPHM re-analysis, $\ln\mathcal{B}_{\rm XPHM/Pv2}=5.6$.
\item[Second round] ``The event has a strong higher\_modes grade (rho\_hom\_proxy \textgreater{} 5) and a mild mass\_position grade (unequal mass ratio q $\sim$ 0.4). This combination suggests that the (2,2)-only template is biased. The action history confirms that an XPHM rerun was performed, and the Bayes factor strongly favors the XPHM model (lnB = 5.59 \textgreater{} 3). Therefore, the current Pv2 posterior is not trustworthy for the population fit, and the event should be excluded from the current fit pending proper higher-mode analysis.''\\ \emph{Decision:} exclude.
\end{description}

\subsection*{Mass outliers and the population check}
\noindent \emph{Event 167236371 (target binary black hole).} First analysis: primary mass $m_1\simeq117\,M_\odot$ ($5\%$ quantile $81\,M_\odot$); population outlier $p_{\min}=0.001$ (strong). This event true source-frame primary mass is $79\,M_\odot$, just below $m_{\max}=80\,M_\odot$; the signal is short and nearly face-on, so the first analysis underestimates the distance and overestimates the source-frame mass.
\begin{description}
\item[First round] ``The event has a strong mass\_position grade due to its high primary mass (m1\_source 5\% quantile = 80.9 Msun, median = 117.0 Msun), which is far above the catalogue's high tail (p99 = 98.7 Msun). The population\_outlier\_p is 0.001, indicating it is confidently outside the bulk of the catalogue. This event would drag mmax upward if included. Since no other rules apply (sampling, fit, higher modes, spins are all normal), and the secondary mass is not in a mass gap (m2\_source 95\% quantile = 108.0 Msun, well above 5 Msun), Rule 2 applies. Per the population influence check protocol, we set include\_in\_population = false and action = check\_population\_influence to determine if the event's inclusion would significantly bias the population fit.''\\ \emph{Decision:} exclude for now; request a population check.
\item[Follow-up] population check, largest shift $+0.20\sigma$ (mmax), effective sample size $1892$.
\item[Second round] ``Rule 2 initially applies due to the strong mass\_position grade (m1 in the pair-instability gap). However, the population influence check has already been performed and shows that the event's inclusion causes a negligible shift in population hyperparameters (max\_abs\_shift\_sigma = 0.196 \textless{} 0.3) with high effective sample size (ess = 1892 \textgreater{}= 50). According to the decision rules, when the influence check shows the event cannot distort the fit, we set r2\_mass\_outlier = false and include\_in\_population = true. The event is a genuine high-mass BBH, not a contaminant, and excluding it would bias the mass distribution. All other diagnostics are clean.''\\ \emph{Decision:} admit.
\end{description}
\noindent \emph{Event 167572031 (mass-gap binary).} First analysis: secondary mass $m_2\simeq4.5\,M_\odot$ ($90\%$ interval $3.5$--$5.8\,M_\odot$); population outlier $p_{\min}<10^{-3}$ (strong).
\begin{description}
\item[First round] ``Rule 2 applies because the mass\_position group has a strong grade (population\_outlier\_p = 0.0). The secondary mass posterior is centered in the lower mass gap (median 4.5 Msun, 95\% quantile 5.78 Msun). While the 95\% quantile is slightly above 5 Msun, the event is statistically an outlier relative to the current population fit (p\_lo = 0.0). According to the decision rules, when Rule 2 applies and no other rule does, and the physics cue (secondary \textless{} 5 Msun) is not definitively settled by the 95\% quantile alone (it is 5.78), we must perform a population influence check. The event is excluded for now to prevent biasing mmin/mmax, and the action is set to check\_population\_influence to determine if it can be re-admitted based on its actual impact on the hyperparameters.''\\ \emph{Decision:} exclude for now; request a population check.
\item[Follow-up] population check, largest shift $-3.10\sigma$ (mmin), effective sample size $4$.
\item[Second round] ``Rule 2 applies because the mass\_position group has a strong grade (population\_outlier\_p = 0.0). The secondary mass is in the lower mass gap region (median 4.5 Msun). Although the 95\% quantile is 5.78 Msun (slightly above the hard 5 Msun cutoff for automatic exclusion regardless of grade), the population influence check confirms that including this event would significantly distort the population fit (mmin shift of -3.1 sigma). The check returned an effective sample size (ess) of 4.3, which is below the threshold of 50, meaning the estimate is unresolved. According to the decision rules, when the influence check is unresolved (ess \textless{} 50), the event must be kept excluded with r2\_mass\_outlier = true. The action is 'accept' because the check\_population\_influence action has already been executed and its result dictates the final decision.''\\ \emph{Decision:} exclude.
\end{description}

\subsection*{A glitch}
\noindent \emph{Event 649919029 (glitch).} First analysis: time-localised residual in H1 of $12.1$ against $2.8$ off-source (strong); all other diagnostics normal.
\begin{description}
\item[First round] ``Rule 1 applies: the time\_localised\_residual group is strong. The H1 residual shows a large excess (12.08) compared to the off-source noise (2.79), indicating a glitch or unmodelled transient in H1 that biases the posterior. Although the masses are normal, the presence of a strong time-localised residual in a single detector suggests the data contain something the template does not describe, making the current posterior untrustworthy for population inference. No benign explanation is visible in the numbers.''\\ \emph{Decision:} exclude.
\end{description}

\end{document}